\pdfoutput=1
\documentclass[10pt,journal,letterpaper]{IEEEtran}
\usepackage{amsmath,amssymb,graphicx,booktabs}
\usepackage[T1]{fontenc}
\usepackage{url}
\usepackage[hidelinks,pdftitle={Contraction-Tightened Tube-Free Robust Predictive Safety Filter},pdfauthor={Jiaxun Sun, Hengyu Xue}]{hyperref}
\newtheorem{proposition}{Proposition}
\newtheorem{lemma}[proposition]{Lemma}
\newtheorem{theorem}[proposition]{Theorem}
\newcommand{\thmlabel}[1]{\phantomsection\label{#1}}
\begin{document}
\title{Contraction-Tightened Tube-Free Robust Predictive Safety Filter}
\author{Jiaxun Sun and Hengyu Xue\thanks{J. Sun is with the Department of Mechanical and Process Engineering, ETH Z\"urich, Switzerland (jiaxsun@ethz.ch). H. Xue is with the School of Transportation Science and Engineering, Beihang University, Beijing, China (hyxue@buaa.edu.cn). This manuscript is an extended version of the paper accepted at the 65th IEEE Conference on Decision and Control (CDC 2026).}}
\maketitle
\begin{abstract}
Predictive safety filters modify a proposed input when needed and keep a certified backup plan for use when no new plan can be certified. The contraction-based filter studied here tightens the constraints of this plan with a scalar bound on the tracking error. We address two sources of conservatism in this filter for a discrete-time pendulum model. First, we tighten the terminal constraint by the finite-step error bound that matches the age of the plan, instead of the infinite-horizon bound, and prove that a stored plan remains executable under the stated model assumptions. Second, we bound the tracking error at each stage by a polygon instead of a metric ball. For a structured two-dimensional difference inclusion, we derive this polygon in closed form, with at most six vertices, and a necessary and sufficient condition for the formula to hold at every step. Under an additional stability condition, we obtain the smallest nonempty closed convex robust positively invariant set and its exact Hausdorff distance to each finite-step polygon. The polygons bound the nonlinear pendulum error and allow the quadratic safety constraint to be tested directly at their vertices. In experiments with a common feedback, candidate class and fallback rule, finite-step terminal tightening at horizon two increases the number of states admitting a certified grid action from 990 to 1,202 of 2,000. Mean intervention decreases by 0.474 on 62 jointly initialized episodes. At horizon ten, the vertex test reduces mean intervention slightly relative to a gradient-based test on the same polygon. The paired mean intervention difference is $-0.00303$ over 100 episodes, with a pointwise 95\% interval of $[-0.00499,-0.00122]$. A separate rigid-body simulation study identifies prediction residuals that violate the predictor's disturbance model; the rigid-body results are therefore empirical.
\end{abstract}

\section{Introduction}
Predictive safety filters modify proposed inputs when needed to satisfy constraints under a specified model. Such a filter can supervise a controller independently of how the controller produces its proposed inputs~\cite{c4}. Following the predictive safety filter of Wabersich and Zeilinger~\cite{c1}, it keeps a feasible backup plan, which is executed when no new plan can be certified. Under bounded disturbances, the conference version of this work~\cite{cdc26} tightens the constraints of this plan by a bound on the tracking error between the plan and the disturbed system, which it obtains from contraction. It certifies the backup plan with fixed ancillary feedback and a scalar tracking-error bound in a constant metric, which gives closed-form constraint margins.

This construction has two sources of conservatism. First, the terminal constraint uses the infinite-horizon error bound even for short horizons, which reserves room for disturbances beyond the planning horizon. Second, the stage safety constraints use a scalar error ball and a global gradient bound, which do not resolve the directions in which disturbances accumulate. This paper addresses both sources of conservatism. We develop the two extensions on the original discrete-time pendulum model and evaluate them separately.

\emph{Finite-step terminal tightening.} For the terminal constraint, we use the finite-step error bound that matches the age of the plan. This bound is a finite geometric sum known from robust MPC (Section~\ref{sec:prior}). We prove that, with this age-indexed bound, a stored plan can still be executed when no new plan can be certified (Theorem~\ref{thm:stored-plan}).

\emph{Directional error bounds.} For the stage constraints, we let the secant slope of the sine in the pendulum error dynamics take any value in its range, independently at each step. This gives a two-dimensional linear difference inclusion. We embed this inclusion in a parameterized family, derive a closed-form expression for its reachable convex hull, and prove a necessary and sufficient condition for this expression to hold at every step (Proposition~\ref{prop:r2-hexagon}). In a stable example that violates the condition, the hull has eight vertices at one step. In the stable range covered by the formula, we obtain the smallest nonempty closed convex robust positively invariant set and its exact Hausdorff distance to each finite-step hull (Proposition~\ref{prop:r2-minimal}). These polygons bound the nonlinear pendulum error (Section~\ref{sec:r2-structured}) and permit direct quadratic safety tests (Lemma~\ref{lem:quad-test}).

\emph{Numerical evaluation.} Paired pendulum experiments isolate the effects of these changes under the same feedback, candidate-generation rule and fallback implementation (Section~\ref{sec:results}). An additional ablation propagates the scalar bound through several metrics (Appendix~\ref{app:metric}). The final example is an empirical study of the prediction errors that arise when a trained policy and its filter use a translational model to control a simulated nonlinear rigid body (Section~\ref{sec:flight}).

\subsection{Related work}
\label{sec:prior}
\emph{Design choices in predictive safety filters.} Besides the error bound, the objective and the feedback of a predictive safety filter affect how much it intervenes. Pizarro Bejarano et al.\ penalize deviations from the proposed policy at multiple prediction steps to reduce chattering~\cite{c6}. For disturbed linear systems, Leeman et al.\ optimize causal feedback responses as part of the safety filter~\cite{c7}. Our pendulum comparison keeps the objective, the gain and every candidate trajectory the same for all certificates, which isolates the actions admitted by the stage and terminal tests.

\emph{Nominal center and tracking-error bounds.} The choice of initial nominal center also affects feasibility. In the robust MPC scheme of Mayne et al., it is a decision variable constrained relative to the measured state; the applied feedback corrects the resulting error~\cite{mayne05}. The conference filter sets the initial nominal center of a new plan to the measured state and keeps the stored centers when it executes the backup plan. For nonlinear dynamics, Bayer et al.\ use discrete-time incremental input-to-state stability to tighten constraints~\cite{c18}, and Sasfi et al.\ use control contraction metrics to bound a continuous-time tracking tube with a varying radius~\cite{c10}. The discrete fixed-gain filter studied here permits a controlled comparison between a scalar radius and directional error bounds.

\emph{Terminal tightening.} K\"ohler et al.\ couple nominal state and tube size at the terminal stage. Their constant-disturbance specialization already uses the finite geometric sum at the horizon, and their recursive-feasibility proof includes a robust terminal successor condition \cite[extended author version, (14), (29), (38c)]{c19}. We apply this finite-step bound to the terminal ball of the conference filter (Section~\ref{sec:terminal}). Our proof that a stored plan remains executable (Theorem~\ref{thm:stored-plan}) tracks the stored nominal center and the age of its certificate.

\emph{Multiple metrics.} In the metric ablation of Appendix~\ref{app:metric}, the minimum over single source metrics in the homogeneous update follows by restricting the nonnegative quadratic-template multipliers of Adj\'e et al.\ to one source at a time \cite[(3.14)--(3.15), Lemma 3.10]{adje}. Wu et al.\ study multiple ellipsoids in dynamic output-feedback MPC~\cite{wu24}. Our comparison concerns how several metrics bound tracking error when the full state is measured and the ancillary feedback is fixed.

\emph{Invariant sets of difference inclusions.} Invariant sets of disturbed linear difference inclusions are a classical topic~\cite{kouramas05}. Athanasopoulos et al.\ establish forward-iteration error bounds for constrained switching and detail the convex construction in Proposition~3 of their extended preprint~\cite{asj17}. Rakovi\'c and Trodden give the corresponding set and support-function fixed points and distinguish minimality within a prescribed family of facet normals \cite[(2.6)--(2.14)]{rakovic25}. Both \cite{asj17} and \cite{rakovic25} assume disturbance sets with nonempty interior. Our disturbance set is a vertical segment, which has empty interior. We treat it directly and identify the vertices at each finite step for a particular two-dimensional matrix family. Evaluating the convex safety quadratic at those vertices is an application of Jensen's inequality.

\section{Model and baseline safety filter}
This section recalls the filter of the conference paper~\cite{cdc26} and the pendulum model used for the extensions.

\subsection{System and scalar error bound}
We consider the system $x^+=F(x,u)+w$, $w\in W$, with measured state $x$, safe set $\mathcal X=\{h\ge0\}$, convex operating domain $\mathcal D$, and input constraint $\mathcal U$. A plan consists of nominal centers $z_i$ and inputs $v_i$ with $z_{i+1}=F(z_i,v_i)$. A plan whose initial nominal center is the current measured state, $z_0=x_t$, is called a \emph{fresh plan}, and its computation \emph{fresh planning}. Between fresh plans the filter applies $v_i+K(x-z_i)$, where $K$ is a fixed ancillary gain.

Contraction of the closed loop bounds the tracking error between the state and the nominal center. For $M\succ0$ let $\|e\|_M=(e^\top M e)^{1/2}$. For differentiable dynamics, discrete-time contraction controls the change between nearby trajectories through the differential map~\cite[Sec.~5]{c12}. Path integration connects a differential bound to incremental stability~\cite{c13}. In the constant metric used here, the conference certificate requires, throughout the operating region, $J_K^\top M J_K\preceq\rho^2 M$, where $J_K=D_x F+D_u F K$, $0\le\rho<1$. Integrating the derivative along an admissible nominal-to-actual segment gives
\[
 \|x^+-z^+\|_M\le \rho\|x-z\|_M+\bar w_M,\qquad
 \bar w_M\ge\sup_{w\in W}\|w\|_M .
\]
For a fresh plan, the error radius after $i$ steps is therefore $\eta_i=\bar w_M(1-\rho^i)/(1-\rho)$. As $i$ grows, $\eta_i$ approaches the infinite-horizon bound $\eta_\infty=\bar w_M/(1-\rho)$ from below. For a half-space with normal $a$ the corresponding offset is $\eta_i\sqrt{a^\top M^{-1}a}$.

\subsection{Baseline filter}
At every update, the filter first attempts fresh planning. For this step, the conference problem~\cite{cdc26} sets $z_0=x_t$ and optimizes the full nominal input sequence. With $R\succ0$, the proposed input $u_t^{\rm des}$ and a tail reference $v_i^{\rm ref}$, its objective is
\[
 \min_{v_0,\ldots,v_{N-1}}\;
 \|v_0-u_t^{\rm des}\|_R^2+
 \sum_{i=1}^{N-1}\|v_i-v_i^{\rm ref}\|_R^2 .
\]
It enforces nominal dynamics, tightened input constraints at $0{:}N-1$, domain constraints at $0{:}N$, safety constraints at $1{:}N$, and terminal membership at $N$.

The terminal ball $X_R=\{\|x\|_M\le r\}$ of the conference filter is robustly invariant under an admissible terminal feedback. Operation starts after a feasible plan is found. If fresh planning fails, the filter executes the next stored action while one remains. Once the stored plan is exhausted, it applies terminal feedback to the measured state.

% Figure 1 is placed here so that it is set on the page on which Section III begins.
\begin{figure*}[t]\centering
\includegraphics[width=.97\textwidth]{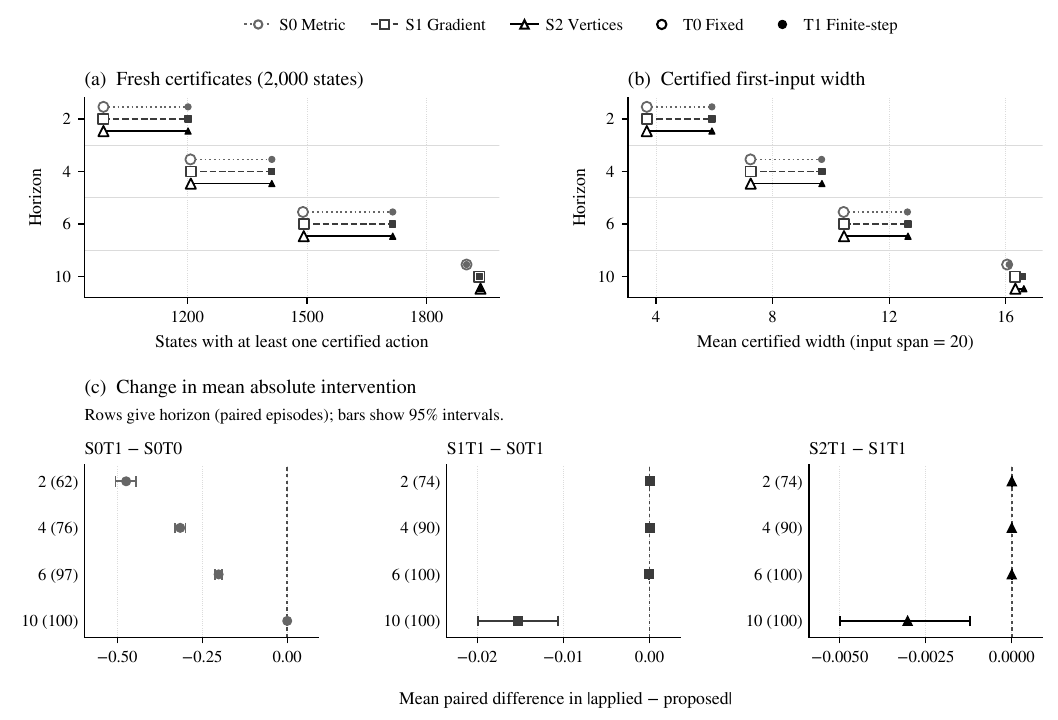}
\caption{Static and closed-loop comparisons of the six stage and terminal configurations. Panels (a) and (b) use 2,000 common test states and 1,001 grid first inputs. Panel (a), labelled ``Fresh certificates'', counts the states admitting at least one certified grid action. The mean width in panel (b) assigns zero width to states without a certified action. Panel (c) shows the paired difference in mean absolute intervention on jointly initialized episodes from the same 100 seeds; the counts next to the horizons give the number of paired episodes. Horizontal bars show pointwise 95\% whole-episode bootstrap intervals. Each comparison in panel (c) has its own horizontal scale.}
\label{fig:factor}\end{figure*}

\subsection{Pendulum and candidate plans}
\label{sec:pendulum}
With angle $\theta$ and angular rate $\omega$, one Euler update is
\begin{align*}
 \theta^+&=\theta+0.1\omega,\\
 \omega^+&=\omega+0.1(5\sin\theta+u)+w_\omega,\qquad |w_\omega|\le0.01 .
\end{align*}
Here $\mathcal D=[-0.5,0.5]\times[-2,2]$, $\mathcal U=[-10,10]$ and $h(x)=1-x^\top Qx$ with $Q=\operatorname{diag}(4,1/4)$. The ancillary and terminal gain is $K=(-15,-11)$. The certificate parameters are $\rho=0.902$, $\bar w_M=0.00472478$, $r=0.12232105$, $\eta_\infty=0.04821201$, and
\[
 M\simeq \begin{bmatrix}0.776765&0.274693\\0.274693&0.223235\end{bmatrix}.
\]
For any two angles in $[-0.5,0.5]$, the secant slope of the sine lies in $[\cos(1/2),1]$. By convexity of the induced norm, the contraction inequality at the two endpoint Jacobians certifies the full interval. The numerical tables use the outward Taylor bound for its lower endpoint. Full-precision constants and exact rational checks are included in the reproducibility package.

The pendulum experiments do not optimize the full input sequence. The filter searches a restricted candidate class in which the first input determines the entire nominal continuation. The first input is taken from a grid of 1,001 values at spacing 0.02. After the first input, the nominal input is $Kz$ inside the original switching ball $\|z\|_M\le r-\eta_\infty$ and $(-30,-14)z$ outside, clipped with the original stage-dependent input bound. All horizons and methods share this grid, clipping and terminal switch. The filter selects the certified grid action nearest to the clipped proposal; ties are resolved in favor of the lower grid index. It stores the nominal centers and inputs of each accepted plan. The numerical comparisons below apply to this restricted candidate class.

The pendulum proposal $u_t^{\rm des}=\operatorname{clip}(-8\theta_t-5\omega_t+6\xi_t,-10,10)$ follows the conference experiment, with standard normal innovations $\xi_t$. A trained actor is used only in the flight study.

\section{Terminal tightening and directional error bounds}
This section presents the two extensions. Section~\ref{sec:terminal} replaces the terminal test, Sections~\ref{sec:r2-structured} and~\ref{sec:r2-limit} derive the error polygons for the stage constraints and their limit, and Section~\ref{sec:r2age} states the resulting tests and proves that the stored plan remains executable.

We compare three stage certificates, that is, three ways of tightening the input, domain and safety constraints at the stages of a plan. The conference filter uses scalar error bounds; the term \emph{tube-free} in the title refers to this original stage certificate (S0). A scalar contraction bound gives closed-form constraint margins, so the online filter does not construct or propagate an error set. For linear constraints, these margins are the support values of the corresponding metric ball. For safety, S0 imposes the global Lipschitz restriction $h(z_i)\ge L_h^M\eta_i$, where $L_h^M$ is a Lipschitz constant of $h$ on $\mathcal D$ in the norm $\|\cdot\|_M$~\cite{cdc26}. The directional variants S1 and S2 use explicit error polygons computed offline for each prediction step. S1 uses the polygon support for state and input constraints and bounds the change in $h$ by a global gradient bound. S2 uses the same polygon and tests the state quadratic directly at its vertices.

Each stage certificate is combined with one of two terminal tests on the terminal ball of the conference filter, T0 and T1, which gives six configurations. Figure~\ref{fig:factor} compares them; Section~\ref{sec:results} discusses the results.

\subsection{Finite-step terminal tightening}
\label{sec:terminal}
The terminal test T0 of the conference filter requires $\|z_N\|_M\le r-\eta_\infty$. It tightens the terminal ball by the infinite-horizon bound, whereas the error of a fresh plan at its terminal stage is bounded by $\eta_N$. The test T1 therefore requires $\|z_N\|_M\le r-\eta_N$ for a fresh plan, which enlarges the admissible terminal radius by $\eta_\infty-\eta_N=\rho^N\eta_\infty$. The switching threshold of the candidate plans in Section~\ref{sec:pendulum} remains $r-\eta_\infty$ under both tests.

A stored plan that is executed after fresh planning fails keeps its nominal center, so its error bound continues to grow. We track this growth by the \emph{certificate age} $\ell$, the number of actions applied since the nominal center of the accepted plan was set to the measured state. At age $\ell$, T1 uses $\eta_{\ell+N}$ in place of $\eta_N$. Theorem~\ref{thm:stored-plan} in Section~\ref{sec:r2age} proves, for the pendulum model, that a plan certified with this age-indexed test remains executable. The key step is that the terminal feedback contracts the nominal terminal state by the factor $\rho$, which compensates for one further step of error growth because $\rho r+\bar w_M\le r$.

\subsection{Closed-form error polygon}
\label{sec:r2-structured}
% Figure 2 is placed here so that it is set on the page of its first reference.
\begin{figure*}[t]\centering
\includegraphics[width=.97\textwidth]{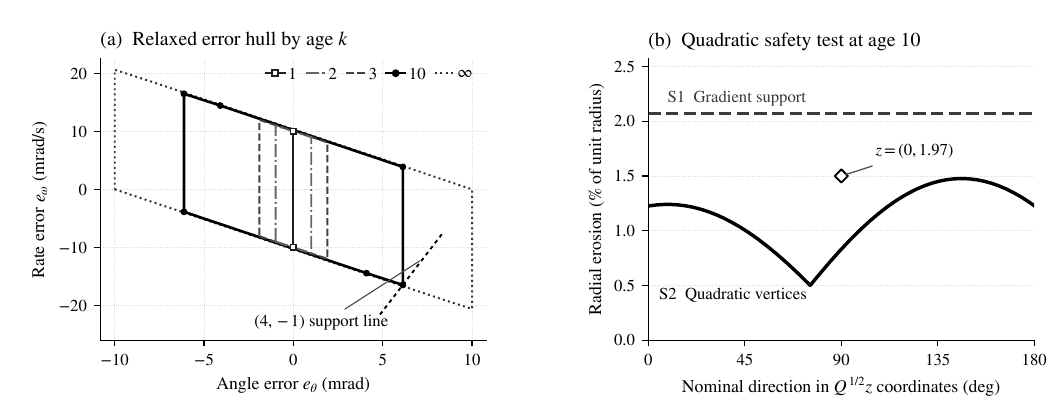}
\caption{Relaxed pendulum error sets and quadratic containment. Vertex and support calculations use the transformed physical coordinates. In the stage example at $k=10$, $z=(0,1.97)$ has the safety-test value 1.01120 under the gradient test (S1) and 0.98667 under the polygon vertex test (S2). The common threshold is one. The diagram illustrates a single stage test; certification of a complete plan also requires the remaining stage, input, domain and terminal conditions. An accepted complete candidate is described in Section~\ref{sec:results}.}
\label{fig:geometry}\end{figure*}

This subsection derives the polygons that bound the pendulum tracking error. We relax the error dynamics to a linear difference inclusion and give the convex hull of its reachable set in closed form.

Let $e=x-z=(e_\theta,e_\omega)$ denote the tracking error. In the coordinates $p=e_\theta$, $q=e_\theta+e_\omega$, its one-step update belongs to the inclusion
\begin{equation}
 p^+=ap+bq,\qquad q^+=-d p+w,\quad
 0\le d\le\delta,\quad |w|\le\sigma .             \label{eq:r2-family}
\end{equation}
The pendulum parameters are $a=0.9$, $b=0.1$, $\delta=(1-\cos(1/2))/2$, $\sigma=0.01$. The secant representation is valid on the certified state domain. The inclusion allows each slope to be selected independently.

The inclusion \eqref{eq:r2-family} has no $q$ term in $q^+$. This structure comes from the ancillary gain. For Euler sampling time $T$ and gravity parameter $G$, the coefficient of $q$ in $q^+$ is $1+T(1+K_\omega)$. Setting $K_\omega=-1-1/T$ and $K_\theta=-G-1/T$ makes this coefficient zero and gives the slope $-TG(1-s)$ for each sine secant $s$. The pendulum gain $K=(-15,-11)$ has this form with $T=0.1$ and $G=5$. Perturbing the gains generally destroys this structure.

For $A_d(p,q)=(ap+bq,-dp)$ and $W=\{0\}\times[-\sigma,\sigma]$, let
\begin{align}
 \mathcal F(C)&=\operatorname{conv}(A_0 C\cup A_\delta C)\oplus W,\nonumber\\
 C_0&=\{0\},\qquad C_{k+1}=\mathcal F(C_k).          \label{eq:r2-geometry-op}
\end{align}
For each point the image at an intermediate slope is a convex combination of its endpoint images. Linearity for fixed $d$ and convexity of $W$ show that $C_k$ is exactly the convex hull of the relaxed reachable set from zero. On the nonlinear plant it gives an outer bound.

The following proposition gives $C_k$ in closed form and characterizes the parameters for which the formula is valid. For these parameters, the quantities $X_k$ and $\sigma+D_k$ of the formula are the half-widths of $C_k$ in the $p$ and $q$ directions, and $B_k$ locates the remaining pair of vertices.

\begin{proposition}[Finite polygon and sharp boundary]
\thmlabel{prop:r2-hexagon}
Let $a,b,\sigma>0$, $\delta\ge0$, and $c=b\delta$. Write $X_0=X_1=D_1=0$ and, for $k\ge2$,
\begin{align*}
 X_k&=aX_{k-1}+b\sigma,\qquad D_k=\delta X_{k-1},\\
 B_k&=aX_{k-1}-b(\sigma+D_{k-1}).
\end{align*}
$C_1=W$. The formula
\begin{equation}
 C_k=\operatorname{conv}\!\left\{
     \begin{array}{l}
         \pm(-X_k,-\sigma),\quad \pm(B_k,-\sigma-D_k),\\
         \pm(X_k,-\sigma-D_k)
     \end{array}\right\}                               \label{eq:r2-six}
\end{equation}
holds simultaneously for all $k\ge2$ if and only if
\begin{equation}
 c\ \le\ c_*(a):=\frac{2a^2}{1+\min(a,1)} .         \label{eq:r2-threshold}
\end{equation}
If \eqref{eq:r2-threshold} holds and $\delta>0$, the numbers of vertices of $C_0,C_1,C_2,\ldots$ are $1,2,4,6,6,\ldots$. For $\delta=0$, $C_k=[-X_k,X_k]\times[-\sigma,\sigma]$ for $k\ge2$.
\end{proposition}
\begin{IEEEproof}
Sufficiency follows by induction on $k$. Necessity follows from a reachable point that lies outside the proposed hull when \eqref{eq:r2-threshold} fails.

\emph{Preliminaries.} Write $X,D,B$ at stage $k$ and use primes for stage $k+1$. Set $m=\min(1,1/a)$. For $j\ge2$, $X_{j-1}/X_j<m$, with limit $m$, because $X_j=b\sigma\sum_{t=0}^{j-2}a^t$. Under \eqref{eq:r2-threshold}, $cm\le a$ and $c(1+am)\le 2a^2$. It follows that $bD\le a X$ and
\begin{equation}
 bD\le a(X+B).                                      \label{eq:r2-max}
\end{equation}
Indeed $X+B=2aX_{k-1}-bD_{k-1}$, so for $k\ge3$ the latter inequality reduces to $c(1+aX_{k-2}/X_{k-1})\le2a^2$. At $k=2$ both sides vanish.

\emph{Sufficiency.} The second stage is a rectangle. For the inductive step suppose \eqref{eq:r2-six} holds at $k\ge2$. The maximum of $s=ap+bq$ at the listed vertices is $X'=aX+b\sigma$ by \eqref{eq:r2-max}. The competing value $-aB+b(\sigma+D)$ is the only one that could exceed $X'$. By symmetry $|s|\le X'$. The pre-disturbance convex hull has vertices among
\[
 \pm(-X',0),\qquad \pm(B',-D'),\qquad \pm(X',-D').
\]
The listed points are attained because the old points $(X,\sigma)$ and $(X,-\sigma-D)$ give the right and lower vertices at endpoint slopes. For containment take $p\ge0$, $t=-dp$. Then $-D'\le t\le0$. The remaining lower slanted face is $t\ge-D'(s+X')/(B'+X')$. The denominator $B'+X'=2aX-bD$ is positive. The face follows from $t\ge-\delta p$, $q\ge-\sigma-D$ and
\[
 \begin{aligned}
 &ap-b(\sigma+D)-[(2a-bD/X)p-X']\\
 &\qquad=(a-bD/X)(X-p)\ge0 .
 \end{aligned}
\]
For $p\le0$ apply symmetry. Adding the vertical interval $W$ translates the lower and upper boundaries down and up by $\sigma$, respectively, yielding \eqref{eq:r2-six} at $k+1$. The strict inequalities $-X'<B'<X'$ and $D'>0$ give six exposed vertices whenever $\delta>0$.

\emph{Necessity.} The displayed points $(X,\sigma)$, $(X,-\sigma-D)$ and $(B,-\sigma-D)$ and their negatives are always reachable for $k\ge2$, irrespective of the proposed hull. Start with all $(d,w)=(0,\sigma)$, change its last pair to $(\delta,-\sigma)$, or change its last two pairs to $(\delta,-\sigma)$. If $c>c_*(a)$, then $c(1+aX_{k-2}/X_{k-1})>2a^2$ at some $k$. The reachable old point $(-B,\sigma+D)$ gives horizontal coordinate $Y=-aB+b(\sigma+D)>X'$. Moreover $Y+B'=a(X-B)>0$ and $B'<X'$. Thus $Y$ exceeds the horizontal support of the proposed next hull even if $B'<-X'$. This proves sharpness for formula \eqref{eq:r2-six}.
\end{IEEEproof}

When \eqref{eq:r2-threshold} holds, Proposition~\ref{prop:r2-hexagon} replaces the repeated hull construction \eqref{eq:r2-geometry-op} by the explicit vertex coordinates in \eqref{eq:r2-six}. The pendulum parameters satisfy \eqref{eq:r2-threshold}, since $c=b\delta<0.01$ and $c_*(0.9)>0.8$, so the pendulum polygon $C_k$ has six vertices for every $k\ge3$. Figure~\ref{fig:geometry}(a) shows these polygons in the physical error coordinates, together with their limit from Section~\ref{sec:r2-limit}.

\emph{Equivalent forms and scope.} For $0<a\le1$, \eqref{eq:r2-threshold} is equivalent to the pair of inequalities $c\le a$ and $c\le a(2a-c)$. For $a>1$, \eqref{eq:r2-threshold} reduces to $c\le a^2$. The necessity proof identifies when the coordinates in \eqref{eq:r2-six} fail. It leaves the number of vertices for other configurations outside this range open.

\emph{A stable example outside the condition.} The parameters $(a,b,\delta,\sigma)=(1/2,1,3/8,1)$ violate \eqref{eq:r2-threshold}, since $c=3/8$ and $c_*=1/3$. At $k=6$ the true relaxed hull has eight vertices and horizontal support $2$. The proposed formula gives $31/16$. The point $(2,1)$ is attained by three steps with $(d,w)=(0,-1)$, two with $(3/8,1)$ and one with $(0,1)$. The entrywise absolute dynamics are bounded by the nonnegative matrix with rows $(1/2,1)$ and $(3/8,0)$, whose spectral radius is below one. Hence the formula can fail even for a uniformly exponentially stable inclusion.

\emph{Boundary cases.} For $\sigma=0$ a zero start remains zero. If $b=0$, then $p$ remains zero and $C_k=W$ for $k\ge1$. At $a=0$, $b>0$, the reachable sets are rectangles of halfwidths $P^+=bQ$, $Q^+=\delta P+\sigma$, initialized at zero. For $\sigma>0$ they converge to halfwidths $(b\sigma,\sigma)/(1-b\delta)$ for $b\delta<1$, and grow without bound for $b\delta\ge1$. The scalar conditions in the positive-parameter region include their equality edges. At $a\ge1$, with $b\sigma>0$, the admissible choice $d=0,w=\sigma$ already gives an unbounded trajectory.

\subsection{Limit polygon and exact Hausdorff distance}
\label{sec:r2-limit}
The sets $C_k$ form an increasing sequence. The next proposition identifies its limit when \eqref{eq:r2-threshold} holds and $0<a<1$, and gives the exact distance between $C_k$ and this limit. The limit is the polygon counterpart of the infinite-horizon bound $\eta_\infty$. For a fixed linear error map, Sun, Xue and Zhao~\cite{sunCCTA26} bound the Hausdorff error of a truncated disturbance sum using an induced-norm contraction rate. For the varying slopes in \eqref{eq:r2-family}, the vertex coordinates give the Euclidean distance to the limit polygon exactly.
\begin{proposition}[Limit and Hausdorff distance]
\thmlabel{prop:r2-minimal}
Under Proposition~\ref{prop:r2-hexagon}, suppose $0<a<1$ and \eqref{eq:r2-threshold} holds. In \eqref{eq:r2-six} replace $(X_k,D_k,B_k)$ by
\[
 X_* = \frac{b\sigma}{1-a},\qquad D_*=\delta X_*,\qquad
 B_*=aX_*-b(\sigma+D_*).
\]
The resulting $C_*$ satisfies $\mathcal F(C_*)=C_*$ and is the smallest nonempty closed convex robust positively invariant set for \eqref{eq:r2-family}. For $k\ge2$ write $u_k=X_*a^{k-1}$ and $v_k=\delta X_* a^{k-2}$. Then for every $n=(s,t)$
\begin{align}
 0&\le h_{C_*}(n)-h_{C_k}(n)\le |s|u_k+|t|v_k,\nonumber\\
 d_H(C_k,C_*)&=\sqrt{u_k^2+v_k^2}.                 \label{eq:r2-gap}
\end{align}
Here $h$ is the support function and $d_H$ uses Euclidean distance in $(p,q)$. In the pendulum coordinates $(e_\theta,e_\omega)=(p,q-p)$ the exact Euclidean distance is $\sqrt{u_k^2+(u_k+v_k)^2}$ for angle measured in radians and angular velocity in radians per second. Its numerical value depends on this coordinate scaling.
\end{proposition}
\begin{IEEEproof}
We first show that $C_*$ is the limit of the sequence and is minimal, and then compare the vertices of $C_k$ and $C_*$.

\emph{Limit and minimality.} The sequence increases by monotonicity of $\mathcal F$ and $0\in W$. The labelled vertices converge to the stated limits. Finite affine images, convex hull and addition of a fixed compact set preserve Hausdorff continuity, so the limit is a fixed point. For any nonempty closed convex robust invariant set $S$, taking $d=w=0$ at each step sends each initial point to zero in the limit, hence $0\in S$. Convexity gives $\mathcal F(S)\subseteq S$, and induction and closure imply $C_*\subseteq S$.

\emph{Distance.} Match the three vertex pairs. Their horizontal and vertical coordinate differences are bounded by $u_k,v_k$, respectively. To verify the middle pair, for $k\ge3$ compute $B_*-B_k=X_*a^{k-3}(a^2-c)$. At $k=2$ it is $X_*(a-c)$. The threshold gives $|a^2-c|\le a^2$ and $|a-c|\le a$. This coupling proves the support and Hausdorff upper bounds. The limit vertex $(X_*,-\sigma-D_*)$ has coordinate gaps at least $u_k,v_k$ to every point of $C_k$ and attains them at the matched corner. The same corner simultaneously maximizes $e_\theta=p$ and minimizes $e_\omega=q-p$, yielding the second distance formula. The support upper bound is attained whenever $st\le0$.
\end{IEEEproof}

By \eqref{eq:r2-gap}, the distance between $C_k$ and $C_*$ decays geometrically at the rate $a$. At $k=1$ and $k=0$ these distance formulas hold with $(u_1,v_1)=(X_*,D_*)$ and $(u_0,v_0)=(X_*,\sigma+D_*)$, respectively. Minimality holds within the class of nonempty closed convex robust positively invariant sets of the inclusion \eqref{eq:r2-family}, whose slope is free at each step; in the sampled pendulum, the slope depends on the nominal and actual states.

\subsection{Stage tests and execution of the stored plan}
\label{sec:r2age}
This subsection states the stage tests of S1 and S2, orders the three stage certificates, and proves the execution guarantee for all six configurations.

Throughout this subsection, $C_j$ denotes the error polygon after $j$ steps from zero initial error, expressed in the physical coordinates $(e_\theta,e_\omega)$. Its vertices follow from the $(p,q)$ vertices of the geometric formula \eqref{eq:r2-six} through the map $(p,q)\mapsto(p,q-p)$. We write $H_C(a)=\max_{e\in C}a^\top e$ for the support function, $Q=\operatorname{diag}(4,1/4)$, and $\mathcal G=\{(\pm4,\pm1)^\top\}$ for the corners of the gradient range on the operating domain $\mathcal D$. The scalar error bound satisfies $\eta_0=0$, $\eta_{j+1}=\rho\eta_j+\bar w_M$, and $E_j=\{e:\|e\|_M\le\eta_j\}$ denotes the corresponding metric ball. The endpoint contraction inequalities and the physical disturbance support imply $C_j\subseteq E_j$ by induction, including after convexification.

The safe set of the pendulum is the ellipse $\{x:x^\top Qx\le1\}$. The following lemma reduces the containment of $z+C_j$ in this ellipse to a test at the vertices of $C_j$.

\begin{lemma}[Quadratic safety test]
\thmlabel{lem:quad-test}
Let $V_j$ contain one representative of each opposite pair of vertices of the centrally symmetric $C_j$, with $V_0=\{0\}$. The containment $z+C_j\subseteq\{x:x^\top Qx\le1\}$ holds exactly when
\begin{equation}\label{eq:r2vtest}
 z^\top Qz+\max_{v\in V_j}\big(v^\top Qv+2|z^\top Qv|\big)\le1 .
\end{equation}
\end{lemma}
\begin{IEEEproof}
There are one, two and three distinct vertex pairs at ages $1$, $2$ and $j\ge3$, respectively. The convex-hull identity for a convex function~\cite[Thm.~2.5.4]{convexnotes} bounds the quadratic at every convex combination by its maximum at the vertices. Necessity follows since the vertices belong to the set. Expanding the two quadratics for $v$ and $-v$ gives~\eqref{eq:r2vtest}.
\end{IEEEproof}

\emph{Stage tests.} For safety, S1 uses $z^\top Qz+\max_{a\in\mathcal G} H_{C_j}(a)\le1$ and S2 uses~\eqref{eq:r2vtest}. Both require $z+C_j\subseteq\mathcal D$ and $v_{\rm nom}+K C_j\subseteq\mathcal U$ through linear support tests. Figure~\ref{fig:geometry}(b) compares the two safety tests for the polygon $C_{10}$.

\emph{Ordering of the certificates.} Integration of the gradient along the segment from $z$ to $z+e$ proves that S1 implies S2. The domain check supplies the gradient range over the entire segment. Since $C_j\subseteq E_j$, all stage offsets used by S1 are bounded by their S0 counterparts. Thus the sets of certified grid actions nest, S0 $\subseteq$ S1 $\subseteq$ S2, when the methods use the same terminal test and check identical candidate sequences. This ordering concerns actions at a common state. Moving to different closed-loop states changes subsequent proposals. For $j=1$, the nominal state $z=(0.499,0)$ shows that the stage inclusion can be strict: the S1 and S2 safety-test values are $1.006004$ and $0.996029$ on the common admissible domain.

\emph{Execution guarantee.} The following theorem states the tests at certificate age $\ell$ and shows that executing a stored plan preserves them until the terminal feedback takes over.

\begin{theorem}[Availability of an age-indexed stored plan]
\thmlabel{thm:stored-plan}
Let the certificate age $\ell$ be the number of actions applied since the nominal center of the accepted plan was set to the measured state. For a stored nominal center $z_0$ and a length-$N$ plan, require $x-z_0\in C_\ell$ for the polygon certificate. At stage $i$ use $C_{\ell+i}$, with domain checks for $0\le i\le N$, safety for $1\le i\le N$ and input checks for $0\le i<N$. The initial measured state must be safe. For S0 use $E_{\ell+i}$ for its stage tests. Terminal T0 uses $Z(\eta_\infty)$ and T1 uses $Z(\eta_{\ell+N})$, where $Z(s)=\{z:\|z\|_M\le r-s\}$ and $X_R=\{x:\|x\|_M\le r\}$. Assume the original certified pendulum model, gain, terminal set and bounded disturbances. From an accepted fresh plan, executing its stored inputs with ancillary feedback and shifting yields another executable length-$N$ certificate. When the stored plan is exhausted, the measured state lies in $X_R$ and the terminal feedback can take over.
\end{theorem}
\begin{IEEEproof}
The proof is an induction over the applied actions. One closed-loop step turns a certificate of age $\ell$ into a certificate of age $\ell+1$ for the shifted plan, which is extended by one stage of terminal feedback.

\emph{One step.} The applied input is $v_0+K(x-z_0)$. The current domain and input tests place both actual and nominal arguments in the verified boxes. The sine secant gives
$e^+=J(c)e+w$ for a common $c\in[\cos(1/2),1]$. The convex-hull recursion for $C$ therefore gives $e^+\in C_{\ell+1}$; the scalar alternative gives $e^+\in E_{\ell+1}$. Successor domain and safety follow from their stage tests. Copy the remaining nominal centers, actions and certificate, increment $\ell$, then append $Kz_N$ and $F(z_N,Kz_N)$. Each stage test carried over from the stored plan keeps its original age.

\emph{Appended stage.} For T1 the original terminal contraction gives, at $s=\eta_{\ell+N}$,
\[
 \|F(z_N,Kz_N)\|_M\le\rho(r-s)
 \le r-(\rho s+\bar w_M),
\]
since $\rho r+\bar w_M\le r$. For T0 use $s=\eta_\infty$ in the same inequality. The appended stages meet the domain and input restrictions because $Z(s)+E(s)\subseteq X_R$ and $KX_R\subseteq\mathcal U$, where $E(s)$ is the metric ball of radius $s$. The original terminal barrier condition follows from $h(0)=1$, $r\le 1/L_h^M$ and $h(z)\ge1-L_h^M\|z\|_M$. The numerical terminal bounds below also verify the safety restriction on the entire terminal ball. S1 and S2 inherit the stage conditions by containment.

\emph{Terminal feedback and induction.} At the original endpoint $z_N+e_N\in X_R$. Its robust invariance and input admissibility give indefinite measured-state control $Kx$. With this linear terminal policy $Kz+K(x-z)=Kx$, so it agrees with the virtually appended stage. A newly accepted plan resets the nominal center to the measured state and sets the certificate age to zero. If fresh planning fails, the filter executes the next stored action while one remains. Once the stored plan is exhausted, it applies terminal feedback to the measured state. Neither branch resets the certificate age, which increases by one after each applied action. This induction certifies sampled-time execution and the availability of a stored sequence.
\end{IEEEproof}

Theorem~\ref{thm:stored-plan} guarantees that the filter can continue after a fresh plan has been accepted: if fresh planning fails, the next stored input is covered by a certificate of the same form, and after the last stored input the terminal feedback applies. The shifted actions need not be a fresh grid candidate. The polygons $C_j$ bound the error accumulated since the nominal center of the accepted plan was set to the measured state; an arbitrary initial error set would require its own propagation.

\emph{Optional terminal check for this pendulum.}
A vertex test with $M$ in place of $Q$ can check $z+C_j\subseteq X_R$. A separate calculation establishes shift compatibility for this model. Use the enlarged slope interval $d\in[0,1/16]$ in $(p,q)$ coordinates. An invariant hexagon containing zero has opposite vertex pairs represented by
\[
 \begin{gathered}(-1/100,-1/100),\quad (127/16000,-17/1600),\\
 (1/100,-17/1600).\end{gathered}
\]
Convexifying its images under the two endpoint maps and adding the vertical noise segment reproduces this hexagon (24 rational vertex images). The largest physical $M$-norm of its vertices is less than $\bar c_M=0.00882$, whereas $(1-\rho)r>0.01198$. All polygons $C_j$ are inside this invariant superset. From $z+C_j\subseteq X_R$ and $0\in C_j$ obtain $\|z\|_M\le r$. Thus
\[
 \sup_{e\in C_{j+1}}\|F(z,Kz)+e\|_M
 \le\rho r+\bar c_M<r .
\]
For every $z\in X_R$ the pendulum metric gives $h(z)\ge0.83392$ and $L_h^M\eta_\infty<0.39421$. The input and domain rows accommodate the radius $r+\eta_\infty$. These estimates prove all appended stage tests. This proves a model-specific terminal alternative. The six experimental configurations use the terminal tests T0 and T1.

\section{Paired pendulum experiments}
\label{sec:results}
The experiments quantify how the two extensions change the set of certified actions and the closed-loop intervention. A static experiment tests the six configurations at common states, and a closed-loop experiment runs them on common episodes, each at the horizons $N=2,4,6,10$.

\subsection{Setup and comparison protocol}
All configurations use the same feedback gain, candidate plans (Section~\ref{sec:pendulum}) and fallback rule, so each comparison changes only the terminal test or the stage certificate. The static experiment (seed 861021) uses 2,000 test states $(0.5q\cos\phi,2q\sin\phi)$ with $q$ uniform on $[0.10,0.95]$ and $\phi$ uniform on $[0,2\pi)$. This radial design weights the interior more heavily per unit area than the outer edge. The closed-loop experiment uses 100 episodes (seeds 862000--862099), whose initial states use $q\in[0.20,0.60]$. For each episode, all configurations use the same initial state, vertical disturbance sequence and standard normal proposal innovations. The state-dependent part of the proposal is recomputed along each trajectory. Each initialized episode runs for 150 updates.

The static experiment tests every grid input at every test state, that is, 2,002,000 state--action pairs per configuration and horizon. A state is called feasible if it admits at least one certified grid action. The certified width at a state is 20 times the fraction of its 1,001 grid inputs that are certified.

In closed loop, an episode is initialized if the filter finds a certified plan at the initial state; otherwise it is an initialization failure, which has no intervention value and remains in the 100-episode initialization denominator. Three paired comparisons each change one element: T1 against T0 under S0, S1 against S0 under T1, and S2 against S1 under T1. Jointly initialized episodes are those in which both compared configurations initialize. Each comparison reports the mean, over jointly initialized episodes, of the difference in per-episode mean absolute intervention $|u_t-u_t^{\rm des}|$. We used 20,000 paired whole-episode bootstrap resamples per comparison. Intervals are pointwise; no simultaneous confidence level over horizons is claimed. The methods, the three comparisons, the experiment and bootstrap seeds and the stopping rules were fixed before the test data were evaluated.

\subsection{Terminal and stage effects}
Figure~\ref{fig:factor} summarizes the static and closed-loop results, Table~\ref{tab:primary} reports the three paired comparisons, and Table~\ref{tab:full} in Appendix~\ref{app:repro} lists the complete results.

\emph{Terminal tightening.} At $N=2$, with the stage certificate S0, replacing the terminal test T0 by T1 increases the number of feasible states from 990 to 1,202 of 2,000. This is a gain of 10.6 percentage points and 223,776 certified state--action pairs. Successful initializations increase from 62 to 74 of 100 episodes. On the 62 jointly initialized episodes, mean absolute intervention decreases from 1.8902 to 1.4163 (25.1\%). T1 also increases the number of feasible states at $N=4$ and $N=6$. At $N=10$, T1 adds 7,193 certified state--action pairs under S0, and the paired intervention interval contains zero.

\begin{table}[t]\centering
\caption{Paired differences in mean absolute intervention for the three prespecified comparisons. Each entry is the first configuration minus the second, averaged over jointly initialized episodes from the same 100 attempts; negative values indicate smaller intervention for the first configuration. Intervals are pointwise 95\% whole-episode bootstrap intervals from 20,000 resamples. $n$ is the number of jointly initialized episodes.}\label{tab:primary}
\footnotesize\setlength{\tabcolsep}{3pt}
\begin{tabular}{@{}lrrcr@{}}\toprule
Comparison & $N$ & Mean difference & Pointwise 95\% CI & $n$\\\midrule
S0T1$-$S0T0 & 2 & $-0.47393$ & $[-0.50518,\,-0.44413]$ & 62\\
 & 4 & $-0.31475$ & $[-0.33067,\,-0.29948]$ & 76\\
 & 6 & $-0.20176$ & $[-0.21253,\,-0.19108]$ & 97\\
 & 10 & $7.09\times10^{-5}$ & $[-3.33\times10^{-4},\,5.23\times10^{-4}]$ & 100\\
\addlinespace
S1T1$-$S0T1 & 2 & $0$ & $[0,\,0]$ & 74\\
 & 4 & $0$ & $[0,\,0]$ & 90\\
 & 6 & $-5.13\times10^{-5}$ & $[-1.13\times10^{-4},\,-5.73\times10^{-6}]$ & 100\\
 & 10 & $-0.01531$ & $[-0.01994,\,-0.01060]$ & 100\\
\addlinespace
S2T1$-$S1T1 & 2 & $0$ & $[0,\,0]$ & 74\\
 & 4 & $0$ & $[0,\,0]$ & 90\\
 & 6 & $0$ & $[0,\,0]$ & 100\\
 & 10 & $-0.00303$ & $[-0.00499,\,-0.00122]$ & 100\\
\bottomrule\end{tabular}\end{table}

\emph{Directional error bounds.} The stage certificates change the paired mean intervention mainly at $N=10$. At this horizon under T1, replacing the stage certificate S0 by S1 adds 46,560 certified state--action pairs and 32 feasible states. Testing the quadratic directly on the same polygon (S2) adds another 3,736 certified state--action pairs and three feasible states. These 3,736 additional pairs belong to 561 states. Under the gradient test they first fail at stages 1, 2, 3 and 4 in 133, 715, 1,661 and 1,227 cases, respectively. The mean certified widths under S0, S1 and S2 are 16.1224, 16.5876 and 16.6249, respectively, on a scale of 20. All three filters initialize on the same 100 episodes. Mean absolute intervention decreases from 0.36024 for S0 to 0.34494 for S1 (4.25\%), and then to 0.34191 for S2 (a further 0.88\%). Relative to S1, S2 reduces intervention on 84 of these episodes and increases it on 16. At $N=2,4,6$, the S2T1 and S1T1 interventions are identical on every jointly initialized episode, although S2 adds 48 and 94 certified state--action pairs at $N=4$ and $N=6$, respectively. In every tested inclusion, no state--action pair certified by the more restrictive method is rejected by the less restrictive one at the fixed numerical tolerance (Appendix~\ref{app:numerics}).

\emph{Two examples.} The first example is a plan accepted by S2T1 and rejected by S1T1. At $N=10$, static state 0 is $(0.222863,1.504078)$. The candidate with first input $-7.72$ satisfies all S2T1 constraints. At its third nominal step, $z=(0.461127,-0.722147)$, the S1 and S2 safety-test values are 1.000488 and 0.992305, respectively, against the threshold 1. Both configurations use the same gain, nominal trajectory and terminal test. The second example is a closed-loop episode in which S2 increases the intervention: on seed 862014, mean intervention increases from 0.811142 under S1T1 to 0.821565 under S2T1. The two trajectories first diverge at step 25 from an identical state and proposal, where the vertex test reduces the intervention by 0.08. This example shows that action-set inclusion at a common state does not imply an ordering of intervention along different closed-loop trajectories.

\subsection{Initialization, fallback execution, and computation time}
\begin{figure*}[t]\centering
\includegraphics[width=.97\textwidth]{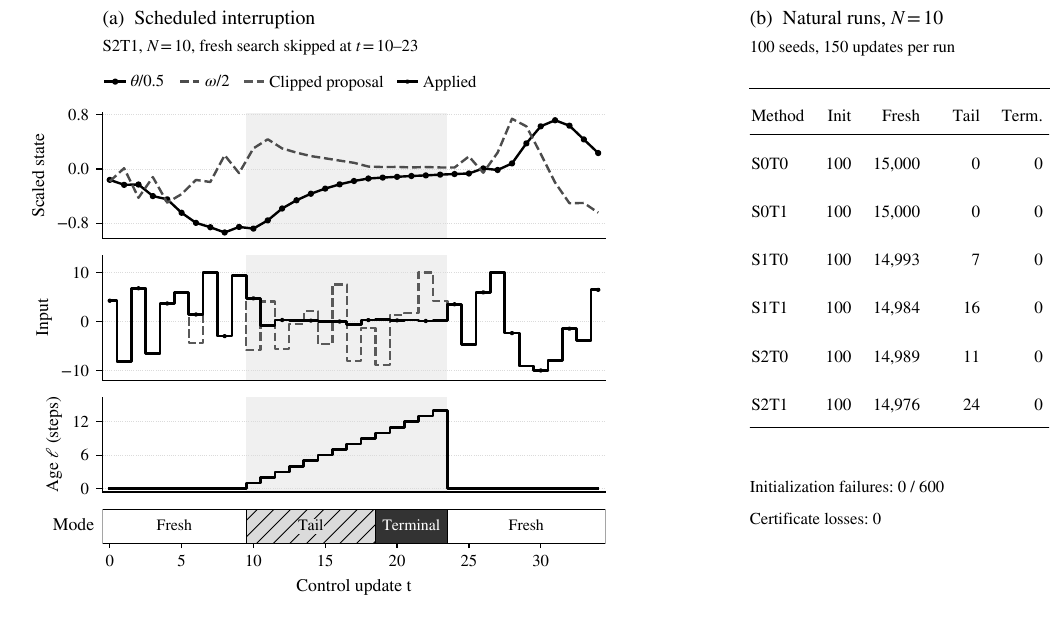}
\caption{Prespecified execution trace for seed 862000, S2T1, $N=10$. Fresh planning is disabled for updates 10 through 23 inclusive. During this interval the filter executes the stored plan with its accumulated certificate age and then switches to measured-state terminal feedback. In both panels, ``Tail'' denotes execution of the stored plan; ``Terminal'' and ``Term.'' denote measured-state terminal feedback. The counts in panel (b), labelled ``Natural runs'', come from the 100 episodes in which fresh planning remained enabled at every step.}
\label{fig:backup}\end{figure*}

All successfully initialized episodes without a forced planning outage ran for 150 steps. Across the six primary configurations and the three metric-ablation configurations A, I and X (Appendix~\ref{app:metric}) at four horizons, the logs contain 478,350 executed controls, including 2,920 actions from stored plans. We observed no state-safety, input or domain violations and no certificate losses after initialization. These runs never switched to terminal feedback. At $N=2$, S0T1 has 26 initialization failures and 468 failed fresh-planning attempts after initialization; after each failed attempt the filter executed the next stored action. At $N=10$, S2T1 executes the stored plan in 24 of 15,000 updates and S1T1 in 16 (Fig.~\ref{fig:backup}(b)). In the prespecified planning outage of Fig.~\ref{fig:backup}(a), steps 10--18 execute the stored plan at certificate ages 1--9, steps 19--23 use measured-state terminal feedback, and fresh planning resumes at step 24. Episodes in which initialization fails are outside the scope of Theorem~\ref{thm:stored-plan}, which starts from an accepted fresh plan.

Ordered enumeration returns the certified grid action nearest to the clipped proposal within the restricted candidate class, together with its complete nominal plan; exhaustive masks use the same evaluator. At $N=10$, the median computation times of an exhaustive mask on 256 matched queries for S0T1/S1T1/S2T1 were 170/170/186\,$\mu$s. Offline construction of the error tables to horizon ten (30 repetitions, including loading where applicable) took median 0.035/1.014/0.975\,ms. The complete online control callback, including the realized proposal, fresh planning or fallback selection, feedback and clipping, had medians 4.29/4.33/4.29\,$\mu$s and 95th percentiles 7.58/7.25/7.50\,$\mu$s on the respective 15,000 attempted updates. These measurements exclude plant stepping, the simulator and data export. Hardware and compiler details, timings of all attempts and the complete experiment wall time are provided with the data. Differences at the sub-microsecond scale do not establish a speed ranking.

\section{Flight simulations and model mismatch}
\label{sec:flight}
This section examines the original contraction filter when the plant differs from the prediction model of the filter. The task is waypoint tracking in three dimensions with a trained policy. On the translational predictor model itself, we compare the filter with an exact directional-support tube. On a nonlinear rigid-body simulator, we measure how far the one-step prediction residual departs from the predictor's disturbance model. The pendulum polygons of Section~\ref{sec:r2-structured} are not used in this study. All results in this section are for one trained policy and a finite set of simulated flights; the study does not estimate variability across training seeds.

\subsection{Predictor model and comparators}
The filter uses a six-state translational predictor. A linear actor with nine gains was trained by Augmented Random Search~\cite{ars} for 72 iterations with training seed 1977. Validation selected iteration 59. The filter optimizes all $3N$ nominal acceleration components around the actor's proposal. All flight comparisons use the same trained policy, initial conditions, commanded references and gusts across methods.

The exact-support comparator is based on the translational error dynamics $e^+=A_K e+B w$, where $A_K=A+BK$ is the predictor's closed-loop matrix. If $W$ is the gust ball and $h_W$ its support function, its row margin after $k$ steps is
\[
 \sum_{j=0}^{k-1}h_W\!\left(B^\top(A_K^j)^\top s\right)
\]
for a constraint normal $s$. This is the support of the finite sum of disturbance images for a fixed linear map~\cite{rakovic05}; here $BW$ occupies a three-dimensional subspace. For the six-state predictor at $N=12$, the contraction filter and an exact directional-support tube each found fresh plans on all 1,920 updates in 24 flights. Their tracking RMSEs were 0.353 and 0.342\,m and their mean interventions were 0.668 and 0.644\,m/s$^2$, respectively. The open-loop and Euclidean Lipschitz comparators remained at their initialized terminal hover.
\subsection{Model mismatch on a simulated rigid body}
Contraction-based motion planning can certify a tracking tube for a specified closed-loop model~\cite{singh17}; output-feedback safety filters also account for state-estimation error under explicit observer assumptions~\cite{c5}. In the rigid-body simulations the predictor uses only position $p$ and velocity $v$. Attitude and rotor states influence the next translation through the inner loop. We therefore examine the one-step modeling residual on the rigid-body simulator.

Per axis the predictor has
$B=(0.02,0.2)^\top$ at $\Delta=0.2$~s and its gust set is a three-dimensional ball of radius $0.18$~m/s$^2$. For the applied, clamped command $u$, write the measured
one-step prediction residual as $(r_p,r_v)$. Every element of the wind image satisfies
$r_p=(0.1~\mathrm{s})r_v$, independently of wind amplitude. The norm of $r_p-(0.1~\mathrm{s})r_v$ therefore measures how far a residual departs from the wind subspace.

\begin{figure*}[t]
\centering
\includegraphics[width=\textwidth]{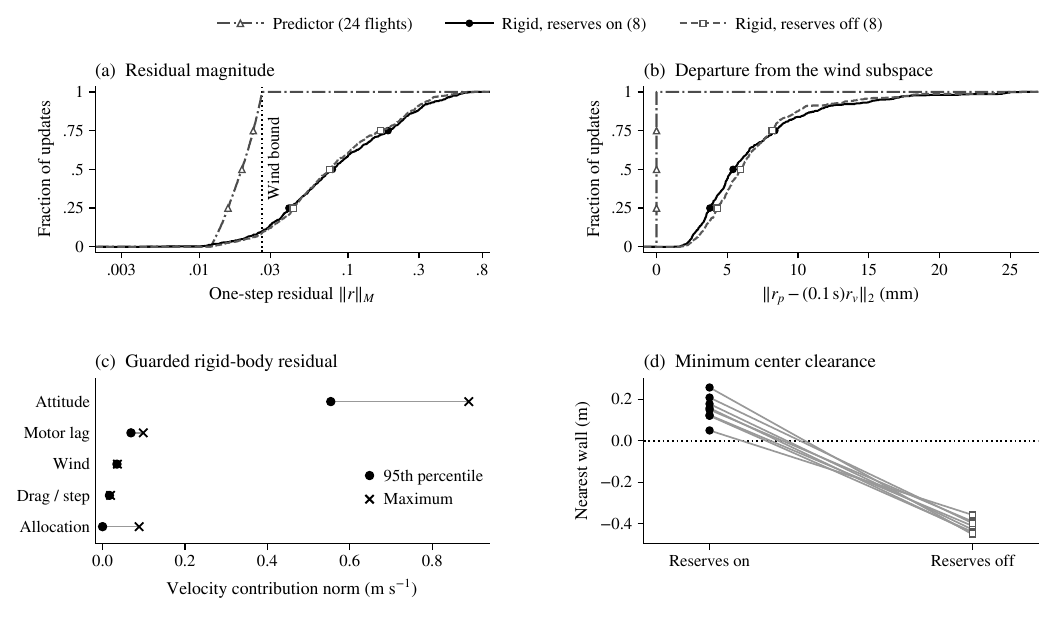}
\caption{Flight model mismatch for the contraction filter at $N=12$. Panels (a) and (b) show empirical distributions over 80 updates per flight. The predictor has 24 flight seeds. The two rigid-body conditions, with and without engineering reserves, share eight seeds, starts, gusts and the trained policy. Panel (b) shows the norm of the wind-subspace identity defect in mm. Panel (c) compares the 95th percentile and maximum of the velocity contribution norms for the 640 updates with engineering reserves (``guarded''). The underlying signed vectors sum to the residual. Opposing component vectors can cancel before the norm is taken. Panel (d) joins the paired minimum clearances of the vehicle center over the 10~ms integration steps. Zero marks the geofence. Crossings occurred in 0 of 8 flights with engineering reserves and 8 of 8 without them.}
\label{fig:r2flight}
\end{figure*}

Figure~\ref{fig:r2flight} compares all 1,920 predictor updates with the 640 updates in each rigid-body condition for the original contraction filter at $N=12$. The two rigid-body conditions run the filter with and without engineering reserves, which are additional planning margins in position, speed and acceleration.
The predictor residual agrees with the modeled wind to $1.3\times10^{-15}$ in the reported coordinates.
On the rigid body the departure from the wind subspace is nonzero on all 640 updates in each condition (absolute projection tolerance $10^{-7}$).
With engineering reserves, $\|r_p-(0.1~\mathrm{s})r_v\|_2$ ranges from 1.25 to 25.81~mm. The $M$-norm of the residual exceeds the predictor's disturbance bound $0.02657$ on 575 of 640 updates. Without engineering reserves the count is 581 of 640.
With engineering reserves the vehicle center stayed inside the geofence (positive center-to-wall clearance) in all eight flights; without them it crossed the geofence in all eight (Fig.~\ref{fig:r2flight}(d)). The closest center-to-wall clearance over all eight flights is $+0.0492$~m with engineering reserves and $-0.4521$~m without them.

\subsection{Residual decomposition and terminal feasibility}
We next decompose the residual into signed contributions and test whether the scalar terminal construction of the filter can absorb it. Appendix~\ref{app:bound} derives the decomposition identity and the uniform bound.

Replaying the recorded clamped commands and gusts reproduces every sampled translation.
We split the midpoint thrust discrepancy into attitude/projection, allocation clipping and rotor lag along the executed hidden-state path. The remaining terms are the held model wind and the difference between the two translational discretizations. Their five signed vectors sum to the measured six-state residual with maximum component error $4.5\times10^{-15}$. With engineering reserves, the 95th percentile of the attitude term is $0.554$~m/s in its velocity block. The corresponding rotor-lag and drag/discretization values are $0.069$ and $0.017$~m/s. With engineering reserves, motor demands are clipped on 77 of 12,800 integration steps, and applied outer commands differ from their pre-clipping values on 81 of 640 updates. Changing the predictor input convention adds a vector in $\operatorname{col}(B\otimes I_3)$ and leaves the departure in Fig.~\ref{fig:r2flight}(b) unchanged.

For the implemented 10~ms integrator, each rotor stays in $[0,6]$~m/s$^2$ and the pre-drag specific-force norm is at most $33.99$~m/s$^2$.
Linear drag makes the speed ball of radius $169.95$~m/s forward invariant over the substeps, with unrestricted position, rotation and angular velocity. Summing the exact discrete substep coefficients on this broad domain gives the uniform bound $\|r\|_M\le 6.411$ (rounded upward).
With engineering reserves, the original terminal radius $r_T=0.9031$ and contraction rate $\rho=0.7889$ require a uniform disturbance radius $w_M\le(1-\rho)r_T=0.1906$ for their scalar invariant-tube test.
The single measured step with engineering reserves at seed 8106, update 40 (zero-based), already requires $w_M\ge0.7060$ on any domain containing that state and command. An analytic witness on the broad domain, a vehicle that is inverted and at rest with zero command and gust, gives $\|r\|_M=1.615$ (rounded).
Thus replacing the wind image by a uniform $M$-ball on this domain fails the existing terminal test, including the finite $N=12$ planning test. A restricted, maintainable attitude/actuator domain or a different terminal certificate would need a separate derivation. The rigid-body results are therefore empirical.

\section{Discussion and conclusions}
For the pendulum model, we extended the contraction-based predictive safety filter of the conference paper~\cite{cdc26} by a finite-step terminal tightening and by directional error bounds. Theorem~\ref{thm:stored-plan} shows that all six combinations of the stage certificates S0--S2 and the terminal tests T0 and T1 keep the stored plan executable when fresh planning fails. The parameter condition of Proposition~\ref{prop:r2-hexagon} states exactly when the closed-form polygon can replace a repeated hull construction. Under this condition and for $0<a<1$, Proposition~\ref{prop:r2-minimal} gives the limit of these polygons and its exact Hausdorff distance to each of them.

Among the four tested horizons, the finite-step terminal test gives the largest reduction in paired mean intervention at $N=2$. At $N=10$ under T1, the polygon bound with the gradient test reduces mean intervention by 4.25\% relative to the scalar bound. The direct quadratic test gives a small additional reduction, although intervention increases in 16 of the 100 paired episodes. The rigid-body simulations reveal residual components outside the assumed wind subspace, and the largest observed residual exceeds the disturbance radius admissible for the original scalar terminal condition.

The guarantees concern sampled states under an explicitly specified discrete-time model, the given feedback and bounded disturbances. The closed-form polygon applies to error dynamics of the form \eqref{eq:r2-family}, which the pendulum inherits from its ancillary gain. For linear tube MPC, Sun, Xue and Zhao~\cite{sunMED26} also tighten constraints against the motion between successive samples. Extending the pendulum guarantee to continuous time would require a bound on that motion for its nonlinear dynamics.

\section*{Code and data availability}
The reproducibility package for this manuscript is available from Jiaxun Sun at \href{mailto:jiaxsun@ethz.ch}{\nolinkurl{jiaxsun@ethz.ch}} on request. It contains the code, data and instructions needed to verify the reported pendulum results, flight diagnostics and figures; Appendix~\ref{app:repro} describes its organization. An interactive demonstration of the flight study, including the trained policy, is publicly available at \url{https://github.com/JinnoNian/cdc26-tube-demo}. Its counts come from a browser export and can differ slightly from the verified local solver records used in this paper. For example, with engineering reserves the browser export reports 572 of 640 updates above the predictor's metric disturbance bound, whereas this paper reports 575.

\appendices
\section{Metric ablation}
\label{app:metric}
This appendix reports a metric ablation of the scalar certificate. It compares a single tuned metric (A) with a bank of several metrics, used independently (I) or with cross-propagation (X).

One physical disturbance set can be bounded in several quadratic norms. For fixed feedback and given a certified gain $\gamma_{ij}$ from norm $j$ to $i$, a bank propagates $s_i^+=w_i+\min_j\gamma_{ij}s_j$, with $w_i=\sup_{w\in W}\|w\|_{M_i}$. The independent version retains only $j=i$. Each linear constraint takes the smallest valid directional offset over this bank. The one-source multiplier interpretation applies to the homogeneous update; using a norm triangle inequality for the disturbance introduces another relaxation. Each physical error lies in every retained ball. This also explains why the polygon hull of all relaxed histories can give smaller directional supports.

The single metric A was selected on a separate set of design states to maximize the number of certified grid actions. The independent (I) and cross-propagated (X) versions use the same metric bank. With terminal test T1 at $N=10$, A, I and X admit at least one certified grid action at 1,920, 1,923 and 1,923 of the 2,000 states, respectively. The corresponding mean widths are 16.3464, 16.4247 and 16.5050. X certifies 8,047 additional state--action pairs relative to I. Across 100 paired episodes, the secondary comparison of mean absolute intervention (X minus I) gives $-0.00296$ with pointwise 95\% interval $[-0.00538,-0.00062]$.

\begin{figure*}[t]\centering\includegraphics[width=.97\textwidth]{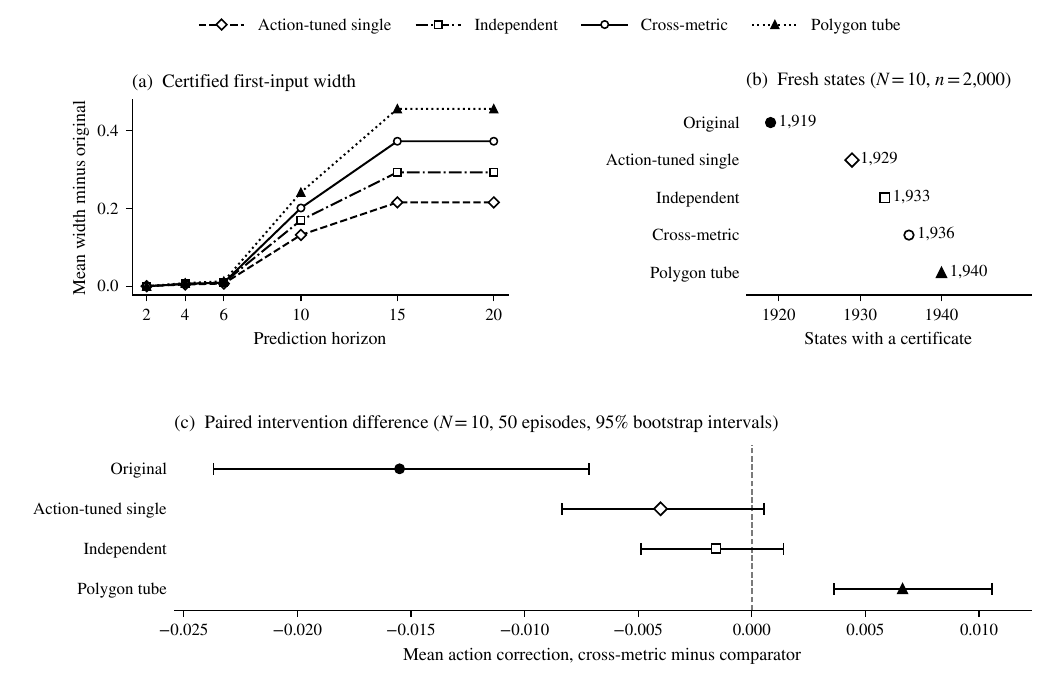}
\caption{Fixed-terminal metric ablation. All panels use the fixed terminal test T0. Panels (a) and (b) use the 2,000 states of the conference benchmark. Panel (a) uses trapezoidal weights on the input grid. Panel (b), labelled ``Fresh states'', counts the states admitting at least one certified grid action. Panel (c) uses the first 50-episode experiment (seeds 1000--1049) and shows the paired difference in mean absolute intervention (labelled ``mean action correction''), X minus each comparator, with 95\% bootstrap intervals. In the legend, ``Original'' denotes the scalar conference certificate S0, ``Action-tuned single'' a single metric tuned for the number of certified actions, ``Independent'' I, ``Cross-metric'' X, and ``Polygon tube'' the relaxed error polygon. Figure~\ref{fig:factor}(c) and Fig.~\ref{fig:backup}(b) report results from the separate 100-episode primary experiment.}
\label{fig:historical}\end{figure*}

Two earlier 50-episode experiments used the fixed terminal test T0 at the same horizon. Their intervals for X minus I are $[-0.00487,0.00139]$ (seeds 1000--1049, Fig.~\ref{fig:historical}) and $[-0.00582,0.00025]$ (seeds 24000--24049). Both include zero. In the second of these fixed-terminal experiments, a two-step disturbance-history comparator also reduced mean intervention relative to X. The evidence across terminal conditions is therefore mixed, and the paired improvement of X over I applies to the T1 comparison.

\section{Complete numerical results and reproducibility details}
\label{app:repro}
\begin{table*}[t]\centering
\caption{Complete results for the six primary configurations. The static columns use 2,000 test states and 1,001 grid first inputs per state. Feasible states admit at least one certified grid action; the mean width is 20 times the certified fraction of the input grid, averaged over all states. The closed-loop columns use 100 attempted episodes of 150 updates; initialization failures equal 100 minus the initialized count. Stored-plan updates execute the stored plan after a failed fresh-planning attempt. No row has terminal-feedback updates, certificate losses, or safety, domain or input violations.}\label{tab:full}
\footnotesize
\begin{tabular}{@{}rlrrrrrrr@{}}\toprule
&& \multicolumn{3}{c}{Static test} & \multicolumn{4}{c}{Closed loop}\\\cmidrule(lr){3-5}\cmidrule(l){6-9}
&& Feasible & Certified & Mean & Initialized & Executed & Fresh-plan & Stored-plan\\
$N$ & Method & states & pairs & width & / 100 & updates & updates & updates\\\midrule
2 & S0T0 & 990 & 368,381 & 3.6801 & 62 & 9,300 & 9,282 & 18\\
2 & S0T1 & 1,202 & 592,157 & 5.9157 & 74 & 11,100 & 10,632 & 468\\
2 & S1T0 & 990 & 368,381 & 3.6801 & 62 & 9,300 & 9,282 & 18\\
2 & S1T1 & 1,202 & 592,157 & 5.9157 & 74 & 11,100 & 10,632 & 468\\
2 & S2T0 & 990 & 368,381 & 3.6801 & 62 & 9,300 & 9,282 & 18\\
2 & S2T1 & 1,202 & 592,157 & 5.9157 & 74 & 11,100 & 10,632 & 468\\
\midrule
4 & S0T0 & 1,208 & 724,610 & 7.2389 & 76 & 11,400 & 11,400 & 0\\
4 & S0T1 & 1,412 & 969,184 & 9.6822 & 90 & 13,500 & 13,500 & 0\\
4 & S1T0 & 1,209 & 725,411 & 7.2469 & 76 & 11,400 & 11,400 & 0\\
4 & S1T1 & 1,412 & 970,236 & 9.6927 & 90 & 13,500 & 13,500 & 0\\
4 & S2T0 & 1,209 & 725,443 & 7.2472 & 76 & 11,400 & 11,400 & 0\\
4 & S2T1 & 1,412 & 970,284 & 9.6931 & 90 & 13,500 & 13,500 & 0\\
\midrule
6 & S0T0 & 1,490 & 1,044,818 & 10.4377 & 97 & 14,550 & 14,550 & 0\\
6 & S0T1 & 1,715 & 1,264,127 & 12.6286 & 100 & 15,000 & 15,000 & 0\\
6 & S1T0 & 1,492 & 1,046,145 & 10.4510 & 97 & 14,550 & 14,550 & 0\\
6 & S1T1 & 1,715 & 1,265,966 & 12.6470 & 100 & 15,000 & 15,000 & 0\\
6 & S2T0 & 1,492 & 1,046,208 & 10.4516 & 97 & 14,550 & 14,550 & 0\\
6 & S2T1 & 1,715 & 1,266,060 & 12.6480 & 100 & 15,000 & 15,000 & 0\\
\midrule
10 & S0T0 & 1,900 & 1,606,661 & 16.0506 & 100 & 15,000 & 15,000 & 0\\
10 & S0T1 & 1,900 & 1,613,854 & 16.1224 & 100 & 15,000 & 15,000 & 0\\
10 & S1T0 & 1,932 & 1,632,991 & 16.3136 & 100 & 15,000 & 14,993 & 7\\
10 & S1T1 & 1,932 & 1,660,414 & 16.5876 & 100 & 15,000 & 14,984 & 16\\
10 & S2T0 & 1,935 & 1,635,031 & 16.3340 & 100 & 15,000 & 14,989 & 11\\
10 & S2T1 & 1,935 & 1,664,150 & 16.6249 & 100 & 15,000 & 14,976 & 24\\
\bottomrule\end{tabular}\end{table*}

Table~\ref{tab:full} reports the results for all six primary configurations. The data include every attempted episode, each initialization failure, the certified action masks and the timing and execution-mode records. An independent implementation in physical coordinates reproduced all 240,240 binary certification results on ten states across the six configurations and four horizons. A separate replay checked each accepted nominal plan, each simulated update and each execution of a stored plan.

Before evaluating the primary test data, we matched all 48,048,000 binary certification results in the historical regression check. For the flight study, retraining with the same seed reproduced the selected policy checkpoint byte for byte.

The reproducibility package (version R2.1, December 1, 2026) opens with \mbox{\path{START_HERE.md}} at its root. The conference paper and its pendulum implementation are in \path{submission/} and \path{sim/}. The trained flight policy is in \path{cdc26-tube-demo/model/}. Under the extension directory, \path{round1/} contains the earlier experiments, including the fixed-terminal metric ablation of Appendix~\ref{app:metric}. The guide \path{round2/REPRODUCE.md} gives the commands to verify the package and to regenerate the primary pendulum results, the flight diagnostics and the figures from the supplied code and data. The file \path{round2/flight/README.md} explains the difference between the browser-export and the verified local flight counts.
\section{Derivation of the rigid-body residual bound}
\label{app:bound}
This appendix derives the residual decomposition shown in Fig.~\ref{fig:r2flight} and the uniform residual bound used in Section~\ref{sec:flight}.

For each spatial axis, the predictor uses $A=\left[\begin{smallmatrix}1&0.2\\0&0.96\end{smallmatrix}\right]$, $B=(0.02,0.2)^\top$. Let $m=20$, $h=0.01$ and $\gamma=0.2$. In the simulator midpoint update let $f_j$ be the pre-drag midpoint specific force (including gravity and gust). Substituting $v_{\rm mid}=v+h(f_j-\gamma v)/2$ into the position and velocity updates gives $x_{j+1}=D x_j+G f_j$, with
\[
 \beta=h(1-\gamma h/2),\quad
 D=\begin{bmatrix}1&\beta\\0&1-\gamma\beta\end{bmatrix},\quad
 G=\begin{bmatrix}h^2/2\\ \beta\end{bmatrix}.
\]
Spatial products with $I_3$ are implicit. Set $L_j=D^{m-1-j}G$. For a clamped command $u$, put $F=u+g e_z$, let $n_j$ and $\bar n_j$ be the start and midpoint axes of thrust, $d_j=n_j^\top F$, $c_j$ the summed clipped rotor demands and $t_j$ the midpoint thrust. Then the terms in Fig.~\ref{fig:r2flight} satisfy the signed identity
\begin{align*}
 r={}&\sum_j L_j(\bar n_jd_j-F)+\sum_j L_j\bar n_j(c_j-d_j)\\
 &+\sum_j L_j\bar n_j(t_j-c_j)+(D^m-A)x\\
 &+\bigl(\textstyle\sum_j L_j-B\bigr)(u+w)+Bw .
\end{align*}
The two coefficient discrepancies in the last two lines give the drag/discretization term. The terms condition on the executed hidden-state history.

The lag update is a convex combination of prior and clipped rotor values. Each rotor remains in $[0,6]$ given a start there; the orientation update preserves $SO(3)$. For each finite substep the angular update maps finite values to finite values. Consequently $\|f_j\|_2\le 24+9.81+0.18=F_{\max}$. The speed ball of radius $V=F_{\max}/\gamma$ is preserved because $\|v^+\|_2\le(1-\gamma\beta)V+\beta F_{\max}=V$. Position is unrestricted in this proof. All entries of $L_j$ are nonnegative and the position column of $D^m-A$ vanishes. For block $b$ (position or velocity), set
\[
 R_b=|(D^m-A)_{b,2}|V+\bigl(\textstyle\sum_j L_j\bigr)_bF_{\max}
        +B_b\,3\sqrt{3}.
\]
The triangle inequality gives $\|r_b\|_2\le R_b$. The two values are approximately 1.44562\,m and 7.83724\,m/s. With $R=(R_p,R_v)^\top$, Cauchy--Schwarz gives $\|r\|_{M\otimes I_3}\le\sqrt{R^\top|M|R}<6.411$, using the flight metric and entrywise absolute value. For this uniform bound, even the $N=12$ finite-step erosion exceeds 28.60, while the original terminal ball with engineering reserves has radius 0.9031. Moreover the largest measured residual already exceeds the admissible \emph{infinite-horizon} scalar disturbance radius on any domain containing that update. These obstructions are specific to this scalar terminal construction.

\section{Numerical implementation and checks}
\label{app:numerics}
All methods use the same double-precision pendulum constants and a feasibility tolerance of $10^{-9}$. S1 and S2 also use an outward offset of $10^{-11}$ on their shared linear rows at positive certificate ages. Theorem~\ref{thm:stored-plan} describes the corresponding tests in exact arithmetic. The static verification reports every certification result that changes between methods. The independent check reconstructs the physical-coordinate hull by taking the convex hull of endpoint Jacobian images and adding the two disturbance endpoints; it evaluates the quadratic at \emph{all} vertices. Thus it checks the transformed closed form and the three-pair implementation by a separate computational route.

For the terminal calculation one can certify uniform slack on all of $X_R$. Since $z^\top Qz\le r^2\lambda_{\max}(M^{-1/2}Q M^{-1/2})$, the safety floor on $X_R$ exceeds 0.83392. This dominates even the asymptotic scalar safety restriction. The coordinate and feedback supports of the ball of radius $r+\eta_\infty$ are within the domain and input bounds. In the planning-outage test the measured-state norm at the first terminal-feedback step is 0.04337, against $r=0.12232$. All eleven stored-plan actions over the complete trace, nine during the outage and two at other updates, had nonzero error relative to their stored nominal center; replaying them as zero-error fresh plans would misrepresent the applied action. These computations and the independent episode-level interval rebuild are included alongside the seed-indexed logs.

One subtlety of switched reachability is the coupling between the history seen by the different disturbance impulses. For the outward pendulum slope interval at $k=4$, in $(p,q)$ direction $(3/88,1)$, enumerating all eight distinct relevant mode histories and all sixteen disturbance-sign words gives the exact support $88813/8800000$. Maximizing each impulse's contribution over its own independent switching history gives an upper bound larger by $6.92405\times10^{-8}$. This small strict gap is an algebraic counterexample to moving the switching maximum inside the sum. The polygon recursion preserves the shared history at the level of the convex hull.

\end{document}